\documentclass[conference]{IEEEtran}
\IEEEoverridecommandlockouts
\usepackage[style=ieee,url=false,doi=false,isbn=false]{biblatex}
\AtBeginDocument{}
\DeclareSourcemap{\maps[datatype=bibtex]{
    \map{\step[fieldsource=journal, final]\step[fieldset=eprint, null]\step[fieldset=archiveprefix, null]\step[fieldset=eprinttype, null]\step[fieldset=primaryclass, null]}
    \map{\step[fieldsource=journaltitle, final]\step[fieldset=eprint, null]\step[fieldset=archiveprefix, null]\step[fieldset=eprinttype, null]\step[fieldset=primaryclass, null]}
    \map{\step[fieldset=month, null]}
  }}
\usepackage{amsmath,amssymb,amsfonts}
\usepackage{graphicx}
\usepackage{tikz}
\usetikzlibrary{quantikz2,arrows.meta,calc}
\usepackage{textcomp}
\usepackage{xcolor}
\usepackage{braket}
\usepackage{physics}
\usepackage{bm}
\usepackage{booktabs}

\definecolor{red}{HTML}{f44336}
\definecolor{orange}{HTML}{FF9800}
\definecolor{green}{HTML}{4CAF50}
\definecolor{blue}{HTML}{2196F3}
\definecolor{indigo}{HTML}{3F51B5}
\definecolor{gray}{HTML}{9E9E9E}

\begin{document}

\title{
  Multi-circuit learning of a differentiable noise model and its identifiability from Fisher information
  \thanks{
    This paper is based on results obtained from a project, JPNP25014, subsidized by the New Energy and Industrial Technology Development Organization (NEDO).
  }
}

\author{
  \IEEEauthorblockN{
    Ryo Sakai and Yu Yamashiro
  }
  \IEEEauthorblockA{
    \textit{JIJ Inc.}, 3-3-6 Shibaura, Minato-ku, Tokyo, 108-0023, Japan
  }
  \IEEEauthorblockA{
    r.sakai@j-ij.com, y.yamashiro@j-ij.com
  }
}

\maketitle

\begin{abstract}
  We present a method for learning a generic, device-wide Markovian noise model end-to-end from the counts of many structurally different circuits at once, since the output of a single circuit leaves such a model underdetermined.
  Every channel, attached to a qubit or a coupler, is a completely positive and trace-preserving map of a prescribed Kraus rank, and the circuits are simulated by a differentiable matrix product density operator.
  On Google's Quantum Virtual Machine, whose true noise is known, the model trained on many circuits of 10 qubits predicts held-out counts better than every single-circuit model in every comparison, and its mean total-variation distance to the true distributions is 7--16 times smaller than theirs.
  The Fisher information shows which circuit families identifiability requires.
  With families designed from this analysis, the data determine every direction of the model but one, apart from redundancies that change no prediction.
  A control model trained on circuits whose outputs factorize into one- and two-qubit patches leaves the coherent errors of the $CZ$ gates almost undetermined and predicts wide entangling circuits worse, whereas the full training set, with shallow circuits that entangle all qubits, determines these errors.
  At 16 qubits, the multi-circuit model again wins every comparison with the single-circuit models and recovers the coherent errors of the $CZ$ gates 4--9 times more accurately than they do, but it underestimates readout errors and idle relaxation.
\end{abstract}


\section{Introduction}
\label{sec:introduction}

Many techniques that deal with noise in present quantum processors, such as error mitigation~\cite{Berg:2022ugn}, noise-aware compilation, and the prediction of whether an algorithm can succeed on a given device~\cite{Ji:2025toi}, benefit from a model that predicts the output distribution of an arbitrary circuit.
Per-component figures of merit such as gate infidelities or $T_1$ and $T_2$ times do not determine how errors compose in a circuit: a coherent over-rotation and a depolarizing error of equal infidelity accumulate differently over a deep circuit~\cite{Wallman:2015uzh,Carignan-Dugas:2023bin}.
This motivates a device-wide model with general channels whose parameters are inferred from the circuits that are actually run.

In ref.~\cite{Sakai:2026eon}, noise channels attached to every gate type, crosstalk interaction, and state preparation and measurement (SPAM) operation were represented by Kraus operators and trained end-to-end through a matrix product density operator (MPDO) simulation~\cite{Verstraete:2004gdw,2021PhRvR...3b3005C,Guo:2023dqn} against the output distribution of a single circuit on IBM hardware.
A single circuit, however, yields one output distribution, in which the effects of all its channels are combined, and many noise models reproduce it equally well, so a transfer to other circuits is not guaranteed.

The natural remedy is to train on many circuits at once, so that the channels are observed in many different combinations.
This is the principle of gate set tomography (GST)~\cite{Nielsen:2020ree}, which also made explicit that a gate set is determined only up to gauge transformations~\cite{Lin:2019fxa,DeMendoza:2026fat}.
Standard GST, however, simulates dense process matrices and is practical for one or two qubits; its scalable linearized variant~\cite{Miller:2026aas} relies on sparse models, small errors, and shallow circuits~\cite{Blume-Kohout:2021ojv}.
Scalable characterization instead restricts the noise to Pauli channels, which randomized compiling enforces on average~\cite{Wallman:2015uzh}: cycle benchmarking~\cite{Erhard:2019cxk}, Pauli-channel estimation~\cite{Flammia:2019lhb,Harper:2020efr}, and sparse Pauli--Lindblad models~\cite{Berg:2022ugn} reach device-sized layers, but twirling averages coherent errors into stochastic ones~\cite{Carignan-Dugas:2023bin}, and some Pauli parameters are unlearnable in principle~\cite{Chen:2022uza,Huang:2022svm}.
Tensor networks have been used to learn a single process~\cite{Torlai:2020fgl} or the correlated channel of one gate layer~\cite{Mangini:2024jyb}, and an MPDO simulator has used gate channels from separate process tomography~\cite{Ma:2024deb}.
None of these trains general noise channels attached to gates end-to-end on the outputs of untwirled circuits at the scale of a device.
Closest in spirit, Ji \textit{et al.}~\cite{Ji:2025toi} fit a physically motivated noise model to the outputs of several application circuits, but with 20 global parameters for each algorithm and device, a gradient-free optimizer, and a standard simulator.

In this work we combine three ingredients that these lines of work have kept apart.
First, we use a generic, device-wide noise model in which every channel is a completely positive and trace-preserving (CPTP) map of a prescribed Kraus rank attached to a specific qubit or coupler.
Second, we train it end-to-end on the counts of many circuits with a likelihood-based loss through a differentiable MPDO, whose cost is linear in the number of qubits for a fixed bond dimension.
Third, we analyze identifiability with the Fisher information of the training data: it shows which combinations of channel parameters the data determine and which they do not~\cite{cramer1999mathematical}.
We test the approach on Google's Quantum Virtual Machine (QVM)~\cite{Cirq}, whose noise model is public,
so that the learned channels can be compared with the truth.

On 10 qubits, the multi-circuit model predicts held-out counts better than every model trained on a single circuit in every comparison.
The Fisher information shows that our initial circuit families leave the coherent errors of the $CZ$ gates and the split between gate and idle errors poorly determined.
With two further families, single-qubit layers with idle gaps and shallow entangling circuits on all couplers, the data determine every direction of the model but one, apart from redundancies that change no prediction.
A control model trained on circuits whose outputs factorize into one- and two-qubit patches leaves the coherent errors of the $CZ$ gates almost undetermined and predicts wide entangling circuits worse, even though the noise of the QVM is strictly local.
At 16 qubits, where an exact density-matrix simulation is not tractable, the multi-circuit model again outperforms all single-circuit models.

This paper is organized as follows.
Section~\ref{sec:method} introduces the noise model and its redundancies, the MPDO simulation, the training, the screen that selects circuits the MPDO simulates accurately, and the identifiability analysis by the Fisher information.
Section~\ref{sec:results} compares the multi-circuit model with the single-circuit models, analyzes identifiability, checks the learned channels against the truth, evaluates the control model, and repeats the study at 16 qubits.
Section~\ref{sec:conclusion} summarizes the findings, gives the reasons for using a tensor network, and states what the test on the QVM leaves open.

\section{Method}
\label{sec:method}

\subsection{Device-wide noise model}
\label{sec:model}

A noise channel is a CPTP map $\mathcal{E}(\rho) = \sum_{k=0}^{r-1} K_k \rho K_k^\dagger$ with $\sum_k K_k^\dagger K_k = I$, where $r$ bounds its Kraus rank.
Following ref.~\cite{Sakai:2026eon}, the Kraus operators of each channel are blocks of a unitary $U(\theta) = e^{iH(\theta)}$ on the system and an $r$-dimensional ancilla~\cite{Stinespring:1955eig}, $K_k = \bra{k} U(\theta) \ket{0}$,
with a Hermitian matrix $H(\theta)$ filled by the real parameters $\theta$.
Every channel is CPTP by construction, $\theta = 0$ gives the identity channel, and a channel of rank $r$ on a system of dimension $d$ ($2$ for one qubit, $4$ for two) has $(dr)^2$ parameters.

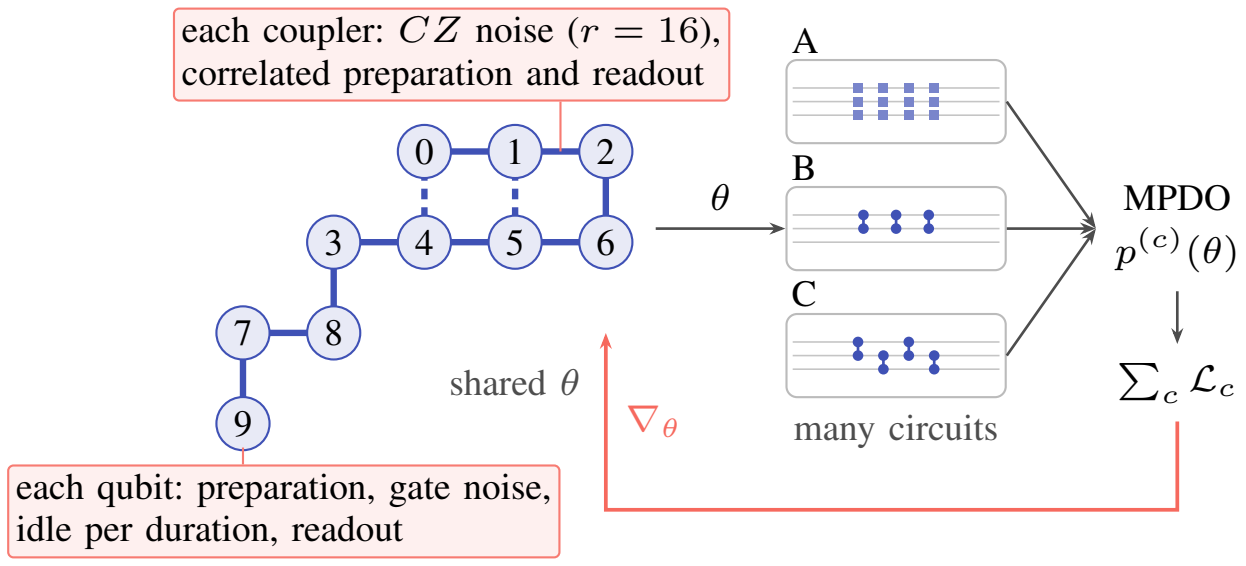
\begin{figure}[t]
  \centering
  \begin{tikzpicture}[
    font=\footnotesize,
    q/.style={circle, draw=indigo, fill=indigo!12, inner sep=0pt, minimum size=10pt, font=\scriptsize},
    path edge/.style={draw=indigo, line width=1.2pt},
    off edge/.style={draw=indigo, line width=1.2pt, dash pattern=on 2pt off 1.5pt},
    ch/.style={draw=red!70, fill=red!8, rounded corners=1pt, inner sep=1.5pt, align=left, font=\scriptsize},
    circ/.style={draw=gray!70, rounded corners=2pt, minimum width=1.45cm, minimum height=0.55cm},
    flow/.style={-{Stealth[length=3pt]}, draw=black!70, line width=0.5pt},
    grad/.style={-{Stealth[length=3pt]}, draw=red!80, line width=0.7pt},
    x=0.6cm, y=0.6cm
    ]
    % device graph: GridQubit (row, col) drawn at (col, -row)
    \foreach \i/\c/\r in {0/6/0,1/7/0,2/8/0,3/5/1,4/6/1,5/7/1,6/8/1,7/4/2,8/5/2,9/4/3}
    \coordinate (q\i) at (\c, -\r);
    \draw[path edge] (q0)--(q1)--(q2)--(q6)--(q5)--(q4)--(q3)--(q8)--(q7)--(q9);
    \draw[off edge] (q0)--(q4) (q1)--(q5);
    \foreach \i in {0,...,9} \node[q] at (q\i) {\i};
    \node[ch, anchor=north west] (cq) at (1.4, -3.45) {each qubit: preparation, gate noise,\\ idle per duration, readout};
    \draw[red!70, line width=0.4pt] (cq.north -| q9) -- ([yshift=-4.5pt]q9);
    \node[ch, anchor=south] (cc) at (6.3, 0.55) {each coupler: $CZ$ noise ($r = 16$),\\ correlated preparation and readout};
    \draw[red!70, line width=0.4pt] (cc.south -| {$(q1)!0.5!(q2)$}) -- ($(q1)!0.5!(q2)$);
    \node[text=black!70, font=\scriptsize] at (7.0, -2.55) {shared $\theta$};
    % circuits
    \foreach \n/\y in {cA/0.55, cB/-0.85, cC/-2.25} \node[circ] (\n) at (11.2, \y) {};
    \node[font=\scriptsize, text=black!70] at (11.2, -3.08) {many circuits};
    \foreach \n in {cA,cB,cC} \foreach \k in {-1,0,1}
    \draw[gray!60, line width=0.3pt] ($(\n.west)+(0.08,0.15*\k)$) -- ($(\n.east)+(-0.08,0.15*\k)$);
    \foreach \x in {-0.42,-0.14,0.14,0.42} \foreach \k in {-1,0,1}
    \fill[indigo!70] ($(cA.center)+(\x-0.05,0.15*\k-0.05)$) rectangle +(0.1,0.1);
    \foreach \x in {-0.36,0,0.36} {
      \draw[indigo, line width=0.5pt] ($(cB.center)+(\x,0.15)$) -- ($(cB.center)+(\x,0)$);
      \fill[indigo] ($(cB.center)+(\x,0.15)$) circle (1pt) ($(cB.center)+(\x,0)$) circle (1pt);
    }
    \foreach \x/\k in {-0.42/1,-0.14/0,0.14/1,0.42/0} {
      \draw[indigo, line width=0.5pt] ($(cC.center)+(\x,0.15*\k)$) -- ($(cC.center)+(\x,0.15*\k-0.15)$);
      \fill[indigo] ($(cC.center)+(\x,0.15*\k)$) circle (1pt) ($(cC.center)+(\x,0.15*\k-0.15)$) circle (1pt);
    }
    \foreach \n/\l in {cA/A, cB/B, cC/C} \node[anchor=south west, font=\scriptsize, inner sep=1pt] at (\n.north west) {\l};
    \draw[flow] (8.55, -0.85) -- node[above, font=\scriptsize] {$\theta$} (cB.west);
    % likelihood
    \node[align=center, font=\scriptsize] (mp) at (14.3, -0.85) {MPDO\\[2pt] $p^{(c)}(\theta)$};
    \foreach \n in {cA,cB,cC} \draw[flow] (\n.east) -- (mp.west);
    \node[font=\scriptsize] (loss) at (14.3, -2.55) {$\sum_c \mathcal{L}_c$};
    \draw[flow] (mp) -- (loss);
    \draw[grad] (loss.south) -- (14.3, -3.95) -- (8.0, -3.95) -- node[right, font=\scriptsize, text=red!80] {$\nabla_\theta$} (8.0, -2.0);
  \end{tikzpicture}
  \caption{
    Device-wide noise model trained on many circuits.
    Left: the 10 qubits used here form a path on the device (solid couplers), and two further couplers connect them off the path (dashed); every qubit and coupler carries its own channels, and one set of parameters $\theta$ is shared by all circuits.
    Right: each training circuit $c$ is simulated by the MPDO, and the gradient of the summed loss of eq.~\eqref{eq:loss} flows back through every circuit.
  }
  \label{fig:overview}
\end{figure}

Unlike in ref.~\cite{Sakai:2026eon}, a channel is attached to a specific physical element rather than to a gate type (see fig.~\ref{fig:overview}),
and the kinds of channel are chosen from the mechanisms present in superconducting processors generally,
not from the noise model of the QVM.
Each qubit has a preparation and a readout channel, and each coupler, a pair of qubits that share a $CZ$ gate, has a correlated preparation and a correlated readout channel.
Each single-qubit gate is followed by the gate noise channel of its qubit, and each $CZ$ by the $CZ$ noise channel of its coupler.
Idling is modeled per moment, a layer of simultaneous gates.
After the gates of a moment, every qubit receives an idle channel that depends on the qubit and on the duration class of the moment: with a $CZ$ ($CZ$ moments) or without (single-qubit moments).
Optionally, the noise channel of a gate is followed by two-qubit crosstalk channels, one for each pair formed by a qubit of the gate and a qubit coupled to it outside the gate.
The circuit begins with preparation and correlated preparation and ends with correlated readout and readout.
The gate noise, idle, crosstalk, and correlated readout channels have the full Kraus rank, $4$ on one qubit and $16$ on two, and can thus represent any CPTP map, including coherent errors such as conditional phases and swap-like rotations together with incoherent ones.

The preparation and readout channels of a qubit have rank $2$ and the correlated preparation channels rank $4$, which suffices to produce every observable effect.
Acting on $\ket{0}$, a rank-2 channel can produce any single-qubit state, and before the measurement it can realize any two-outcome measurement.
Rank 4 does the same for a coupler prepared in $\ket{00}$, so higher ranks would only add unobservable directions.
The correlated readout channels keep the full rank, because each is followed not by the measurement itself but by further channels: those of the neighboring couplers and the readout channels of the qubits.
For the 10 qubits and 11 couplers used below, the model without crosstalk has 83 channels and $95{,}168$ real parameters.

The model is still redundant in two ways.
First, the correlated SPAM channels of a coupler can also act on each of its qubits alone, so they overlap with the per-qubit SPAM channels (the SPAM redundancy).
Second, the model has a gauge freedom of the kind known from GST~\cite{Nielsen:2020ree,Lin:2019fxa}: inserting an invertible map $M$ and its inverse between every two consecutive operations changes no outcome probability.
In GST any $M$ is allowed, whereas here the transformed operations must again have the form of the model.
Since one and the same noise channel follows every single-qubit gate of a qubit, $M$ must commute with every single-qubit unitary, which leaves the depolarizing maps $D_\lambda(\rho) = (1-\lambda)\rho + \lambda \Tr(\rho) I/2$, with one parameter $\lambda$ per qubit.
Changing $\lambda$ shifts the preparation error and the readout errors $p_{01}$ and $p_{10}$ by order $\lambda$, where $p_{01}$ is the probability of reading 0 for a qubit exactly in $\ket{1}$ and $p_{10}$ that of reading 1 for $\ket{0}$.
The probability of reading 1 directly after the preparation (SPAM $p(1)$) is unchanged, and $p_{01} - p_{10}$ and the quantities of all other channels change only by order $\lambda$ times an error rate.

\subsection{MPDO forward model}
\label{sec:mpdo}

As in ref.~\cite{Sakai:2026eon}, circuits are simulated with an MPDO, in which each site tensor carries, besides its physical and bond indices (dimension $\chi$), an inner index (dimension $\kappa$) that purifies the mixed state locally~\cite{Verstraete:2004gdw,2021PhRvR...3b3005C},
so that truncation preserves positivity~\cite{Werner:2015yxz,Guo:2023dqn}.
A noise channel multiplies the inner dimension by its rank; a singular value decomposition truncates it back to $\kappa$.
Unlike ref.~\cite{Sakai:2026eon}, we place the whole Kraus index of a two-qubit channel on one of its two sites rather than splitting it between them~\cite{Werner:2015yxz}.
The Kraus index then enlarges only the inner dimension of that site, and the channel acts on the other site through one input and one output index, of joint dimension $4$.
The shared bond thus grows by at most a factor of $4$ regardless of the rank, whereas a split index lets the bond grow with the rank.
In separate benchmarks this reduces the truncation error of rank-16 channels by one to two orders of magnitude at the same $\chi$.
Gates on qubits that are not adjacent in the MPDO are applied with swaps, and the site order is chosen to need few of them.
The probability of an observed bitstring is a contraction of the MPDO with the physical indices fixed,
and the whole pipeline is differentiable in JAX~\cite{jax}, with gradients through the truncating decompositions~\cite{Liao:2019bye}.
All MPDO training and prediction use $\chi = 8$ and $\kappa = 16$ in single precision.

\subsection{Multi-circuit training}
\label{sec:training}

For a circuit $c$ with counts $n_x$ over $N_c$ shots and model probabilities $p_x$, where we omit the label $c$ on $n_x$ and $p_x$, the loss is the Kullback--Leibler divergence from the empirical distribution to the model,
\begin{align}
  \mathcal{L}_c(\theta) = -\frac{1}{N_c} \sum_x n_x \log \tilde{p}_x(\theta) - S_c,
  \label{eq:loss}
\end{align}
where $S_c$ is the Shannon entropy of the empirical distribution $n_x/N_c$ and $\tilde{p}_x$ is the model probability $p_x$ kept away from zero by a floor, since the model can assign a vanishing probability to an observed outcome.
Training has two stages.
The first uses $\tilde{p}_x = p_x + f_c$ with $f_c = 1/(10 N_c)$, which gives every outcome a gradient.
This loss, however, is not minimized by the empirical distribution: its minimizer gives more probability to frequent outcomes and less to rare ones.
The second stage continues from the first with $\tilde{p}_x = \max(p_x, f_c)$, whose loss is minimized by the empirical distribution itself.
It cannot replace the first stage, since an outcome below the floor receives no gradient.
A training step averages the gradients of a minibatch of circuits, filled by going through the circuit families of sec.~\ref{sec:setup} cyclically and drawing a random circuit from each.
The first stage uses minibatches of eight circuits.
It runs AdamW~\cite{loshchilov2018decoupled} with weight decay $10^{-4}$ and a learning rate of $10^{-3}$ decaying as a cosine to $5 \times 10^{-5}$ over 200 steps, starting from near-identity channels ($\theta$ drawn with standard deviation $10^{-3}$).
The second stage uses minibatches of five circuits and a learning rate of $2 \times 10^{-4}$ decaying to $10^{-5}$ over 300 steps.
In both stages the averaged gradient is clipped to unit norm.
In the first stage, each circuit's gradient is in addition clipped to unit norm before the averaging, so that no circuit dominates a step.
Every 50 steps (every 20 for a single-circuit model), each stage evaluates the mean loss on a set of validation circuits, which contribute no gradients, and keeps the parameters of the last evaluation that improved on the previous best by more than $10^{-4}$.
A single-circuit model is the special case in which the training and validation sets consist of that one circuit.
Each model is trained once.

\subsection{The faithful regime}
\label{sec:faithful}

Learning through a truncated simulator is meaningful only where the truncation is small compared with the effect of noise;
otherwise the channels absorb truncation errors that differ from circuit to circuit.
We keep a candidate circuit only if the total-variation distance (TV) between its output distributions from the MPDO at $\chi = 8$ and from the exact density matrix does not exceed $0.02$,
and if the entropy of its counts lies at least $0.2$ nats below that of the uniform distribution.
The circuits that pass this screen form the faithful regime, and all others are discarded.
The screen excludes the deepest circuits.
Because the noise of the QVM is weak, deep circuits stay strongly entangled: a 10-qubit ripple-carry adder with 186 $CZ$ gates is not reproduced faithfully even at $\chi = 32$, in line with the depth limit of MPDOs~\cite{Guo:2023dqn}.
At 16 qubits (see sec.~\ref{sec:wide}), where the exact density matrix is out of reach, the screen compares $\chi = 8$ with $\chi = 16$ instead.

\subsection{Identifiability by the Fisher information}
\label{sec:fisher_method}

We ask which changes of the channels the training data can detect.
Because many $\theta$ give the same channel, we answer in coordinates of the channels themselves.
They are entries $R_{ij} = \Tr[P_i\, \mathcal{E}(P_j)]/2^m$ of the Pauli transfer matrix of every channel instance on $m$ qubits, with $P_i$ the Pauli operators.
Trace preservation fixes the entries with $P_i = I$.
Of the others, we use those that can alter, to first order, an outcome probability of some circuit, not necessarily a training circuit.
A preparation channel acts on a fixed state, and a readout channel is followed by a measurement in the $Z$ basis, so only part of their entries qualify.
The coordinates are $12$ entries for a single-qubit gate noise or idle channel, $240$ for a $CZ$ noise channel, $3$ for a preparation and $4$ for a readout channel, and $15$ and $48$ for the correlated preparation and readout of a coupler.
Thus the 10-qubit model has $3{,}763$ coordinates in total.

The derivatives $\partial_a p_x^{(c)}$ of every outcome probability with respect to the coordinates follow by reverse-mode differentiation through the exact density matrix, which limits this analysis to 10 qubits.
The Fisher information of the training data is
\begin{align}
  F_{ab} = \sum_{c} N_c \sum_x \frac{\partial_a p_x^{(c)} \, \partial_b p_x^{(c)}}{p_x^{(c)}}.
  \label{eq:fisher}
\end{align}
We evaluate $F$ at the true channels (see sec.~\ref{sec:identifiability}), so it characterizes the design of a training set rather than a particular fit.

The eigendecomposition of $F$ answers three questions at once.
First, the eigenvectors with vanishing eigenvalue span the null space, the changes of the channels that no training circuit detects to first order in the change.
They are in general combinations of many coordinates, and the gauge and SPAM-redundancy directions of sec.~\ref{sec:model} lie among them exactly.
Second, along every other eigenvector the inverse eigenvalue is the Cram\'er--Rao lower bound on the variance of an unbiased estimate~\cite{rao1945information,cramer1999mathematical}.
Third, the spectrum shows how reliable the count of null directions is.
Numerically we count as null the eigenvalues below a cut-off, which we set to $10^{-10}$ times the largest eigenvalue.
For the training set of sec.~\ref{sec:setup} the largest eigenvalue is about $10^{10}$, so an eigenvalue below the cut-off means an error bar above one along its eigenvector, more than the range of any coordinate ($|R_{ij}| \le 1$).
Where a gap separates the null eigenvalues from the others, the dimension of the null space does not depend on the cut-off.

Null directions and eigenvalues refer to coordinates and are hard to interpret by themselves.
However, every quantity by which a channel is commonly characterized is a function $g$ of its coordinates, because the Pauli transfer matrix determines the channel.
Error probabilities, such as that of a Pauli error after a gate, are linear in them.
The conditional phase and the swap angle of a $CZ$ are angles of the dominant Kraus operator, and the incoherent part of its noise is one minus the largest eigenvalue of the Choi matrix; these are nonlinear and are differentiated automatically.
The gradient $\nabla g$ with respect to the coordinates turns the eigendecomposition of $F$ into two numbers for each such quantity.
The null fraction $\lVert \Pi_0 \nabla g \rVert / \lVert \nabla g \rVert$, with $\Pi_0$ the projector onto the null space, measures how much of $g$ the data leave undetermined, and we call $g$ determined when this fraction vanishes.
For a determined quantity, $\sigma_g = (\nabla g^{\top} F^{+} \nabla g)^{1/2}$, with $F^{+}$ the pseudo-inverse, is its Cram\'er--Rao error bar.
A statement about thousands of coordinates thus becomes a statement about which named error of which qubit or coupler the circuits determine, and how well.

The Cram\'er--Rao bars assume that an estimate can deviate from the truth to both sides.
This fails at the QVM's channels, which lie on the boundary of the set of completely positive (CP) maps:
some $CZ$ noise channels are unitary and some single-qubit gate noise channels are the identity, the idle channels have no thermal excitation, and the preparation is ideal.
Such channels have less than the full rank, and a change that raises their rank, such as adding an incoherent part to a unitary channel, is CP with one sign only.
We therefore also report error bars with $F$ restricted to the changes that keep the rank of every channel, since these changes can have either sign.
These are the bars of an estimator that knows the ranks, and they are smaller than the unrestricted ones.
For a low-rank truth, positivity is known to act like such a rank constraint~\cite{Kalev:2015ytr}.

\section{Results}
\label{sec:results}

\subsection{Experimental setup}
\label{sec:setup}

We sample the data from the default noisy QVM of Cirq~\cite{Cirq} for the willow\_pink processor, simulated by qsim~\cite{Isakov:2021xrw}.
Its noise model is built from the processor's stored calibration and has four parts.
Each gate is followed by a depolarizing error whose strength is the calibrated Pauli error of the gate minus the contributions of relaxation and, for a $CZ$, of its coherent error, so that the total matches the calibration.
Where this difference is negative, there is no depolarizing error.
Each $CZ$ is also followed by a coherent $\mathrm{FSim}$ error with a swap angle $\vartheta$ and a conditional phase $\phi$.
Every qubit undergoes thermal relaxation and dephasing ($T_1$, $T_\phi$) after every moment for the duration of the moment ($25$~ns without and $42$~ns with a $CZ$).
Readout is preceded by a generalized amplitude damping.
Every channel of the QVM acts on the qubits of its own operation, so the QVM has neither crosstalk nor correlated SPAM, although our model can represent both.
Our model is given the connectivity, the moment structure, and the gate times, but neither the kind nor the strength of any error.

All circuits run on the same 10 qubits, a path on the device whose induced subgraph has 11 couplers, two of which are off the path.
All single-qubit gates are native $\mathrm{PhasedXZ}$ gates, so that one noise channel per qubit applies to all of them.
The circuits come from ten designed families and from algorithm circuits, as listed in table~\ref{tab:families}:
random single-qubit layers of depth 1 to 32 without entangling gates (A),
and the same with gaps, in which each qubit skips its gate with probability $1/2$ in each layer except the first and the last and thus idles between two of its own gates (H);
repeated $CZ$ on one coupler, with one random single-qubit gate on each of the other qubits (B),
and cross-entropy benchmarking on a single coupler after a layer of random single-qubit gates on all qubits (P);
brick circuits in the style of cross-entropy benchmarking (C) and their mirrored versions (D);
shallow cross-entropy benchmarking over all couplers (X): two to four cycles, each of random single-qubit gates and the $CZ$ gates of one of three sets of disjoint couplers in turn;
repeated parallel $CZ$ layers (E);
random circuits in which each $CZ$ of a brick layer is present only with some probability (R);
and random reversible logic compiled to $CZ$ (V).
The families H and X were added after the identifiability analysis of sec.~\ref{sec:identifiability} showed what the others leave undetermined, and P for the patch control below.
Instances of Bernstein--Vazirani (BV) and Deutsch--Jozsa (DJ) circuits, standard algorithms that are shallow enough to pass the faithfulness screen of sec.~\ref{sec:faithful}, form an out-of-distribution test set~\footnote{
  The 11 algorithm circuits are only six distinct circuits, some sampled more than once with independent shots (a DJ circuit with a linear oracle is identical to a BV circuit).
  These algorithms measure only the nine qubits of their input register.
}.
Each circuit is sampled twice, the designed ones with $32{,}768$ shots on all 10 qubits: the first sample serves training and validation, and the second, the evaluation shots, is reserved for the comparisons below.
After the screen, the families A--E, R, and V are split into training, validation, and test circuits without overlap.
Within each family the circuits are ordered by size (the number of gates and noise channels in the simulation) and distributed over the three sets in a fixed repeating pattern, so that every set covers shallow and deep circuits.
H, P, and X provide training and validation circuits, and the algorithm circuits are held out from the multi-circuit model.
The families H, P, and X and six B circuits on the two couplers off the path were added after the screen and satisfy its criterion under the true channels with TV at most $0.016$.
We train 12 single-circuit models, each on one circuit: two each from the families C, D, and V, one each from A, B, E, and R, and two on algorithm circuits.
In the designed families no test circuit is the training circuit of a single-circuit model.
This does not hold for the algorithm circuits, some of which coincide with the training circuits of the two models trained on them; we do not compare these two models on any of the 11.
Of the $12 \times 36$ pairs of a single-circuit model and a test circuit, this leaves $432 - 2 \times 11 = 410$ comparisons.

Because the QVM's noise is local, one may ask whether every channel could be learned from circuits that exercise one part of the device at a time.
Among our families, the circuits of this kind are A, B, and H and the per-coupler cross-entropy circuits P, which resemble those Google uses to calibrate its two-qubit gates~\cite{Arute:2019zxq}.
In such a circuit the qubits form patches of one or two qubits, no gate acts across two patches, and under local noise no channel does either.
Its output distribution is then the product of the distributions of its patches, so a model without correlated SPAM could be fitted by simulating each patch separately, without a tensor network, at any width.
We train the same model in the same way on 87 such circuits and call it the patch control.
The circuits are the A, B, and H circuits of the training set, including the six B circuits on the two couplers off the path, and P circuits of depth 4, 8, and 16 on all 11 couplers.
The control's training set is thus the full training set without the families C--E, R, V, and X, whose circuits entangle many qubits and do not factorize into patches.

\begin{table}[htbp]
  \centering
  \caption{
    Circuits in the faithful regime by family and set.
    Test circuits come from the designed families or are the algorithm circuits (Alg.), which are out of distribution (ood).
    The patch control trains on the families A, B, H, and P.
  }
  \label{tab:families}
  \setlength{\tabcolsep}{4pt}
  \begin{tabular}{lcccccccccccc}
    \toprule
    Set & A & B & C & D & E & H & P & R & V & X & Alg. & Total \\
    \midrule
    Train & 21 & 25 & 7 & 7 & 5 & 8 & 33 & 23 & 4 & 27 & -- & 160 \\
    Val. & 3 & 3 & 1 & 1 & 1 & 4 & 11 & 3 & 1 & 3 & -- & 31 \\
    Test & 6 & 5 & 2 & 2 & 2 & -- & -- & 7 & 1 & -- & 11 & 36 \\
    \bottomrule
  \end{tabular}
\end{table}

We compare the multi-circuit model with another model on a test circuit by a $z$-score:
the difference $\Delta\mathrm{NLL}$ of their negative log-likelihoods (NLL) on the evaluation counts, that of the multi-circuit model minus that of the other, divided by its standard error over the shots.
Both likelihoods carry the floor $f_c$ of the first stage of training (see sec.~\ref{sec:training}).
The multi-circuit model wins when $z < -2$, loses when $z > 2$, and ties otherwise.
Because the QVM is a simulator, we also know the true output distribution of each test circuit and report the TV to it.
The learned models make all predictions through the same MPDO as in training.

\subsection{Many circuits versus one}
\label{sec:dominance}

\begin{figure*}[t]
  \centering
  \includegraphics[width=\textwidth]{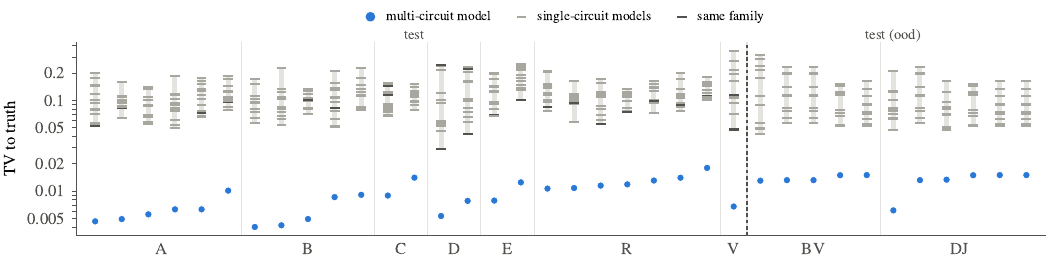}
  \caption{
    TV to the true distribution on every test circuit, grouped by family and, within a family, sorted by the TV of the multi-circuit model.
    Ticks show the 12 single-circuit models (dark when trained on a circuit of the same family) and dots show the multi-circuit model, which wins every comparison by held-out NLL.
    On the out-of-distribution (ood) circuits only the 10 single-circuit models trained on designed circuits are shown; the other two are trained on algorithm circuits, which coincide with some of these.
  }
  \label{fig:dominance}
\end{figure*}

Figure~\ref{fig:dominance} compares the TV to the truth of the multi-circuit and single-circuit models.
The multi-circuit model wins all 410 comparisons with the 12 single-circuit models, as it already does after the first stage alone.
On each of the 36 test circuits, its TV to the true distribution is less than a third of that of the best single-circuit model,
and its mean TV is $0.01$, against means of $0.073$ to $0.162$ for the 12 single-circuit models.
The single-circuit models fit their own circuits but not the others.
The learned channels are not adapted to the truncation of the simulator: applied without truncation, in an exact density-matrix simulation, they give the same 410 verdicts and the same mean TV.

Nor does the advantage come from the larger number of shots, of which a single-circuit model sees at most $1/160$.
A 10-qubit circuit has $2^{10} - 1 = 1{,}023$ independent outcome probabilities, so however many shots it is given, it leaves at least $2{,}740$ of the $3{,}763$ directions of the model undetermined.
The 160 training circuits together leave $165$ (see sec.~\ref{sec:identifiability}).

\subsection{Identifiability and the learned channels}
\label{sec:identifiability}

To compare learned channels with the truth, we convert the QVM's channels into our parameterization.
The true channels that follow an operation are composed into one, its Kraus operators are completed to a Stinespring unitary, the correlated SPAM channels are set to the identity, and the readout error of each qubit becomes a rank-2 channel with the same transition probabilities.
The converted model reproduces the true output distributions of the training and validation circuits to a TV below $2 \times 10^{-6}$ in single precision.
The generic model thus contains the device, and every discrepancy of a learned model comes from estimation, optimization, or truncation rather than from the model class.

\begin{figure}[t]
  \centering
  \includegraphics[width=\hsize]{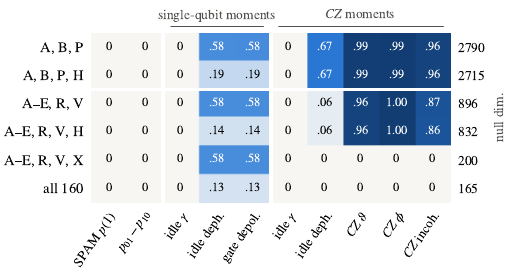}
  \caption{
    Largest null fraction (0: determined) over the qubits or couplers of each quantity, from the Fisher information of a set of training circuits at the true channels (10 qubits, exact density matrices).
    Columns: the idle and gate noise channels are grouped by the kind of moment in which they act.
    Rows: sets of families; A, B, P, H is the training set of the patch control, and A--E, R, V stands for the 86 circuits analyzed first, without the six B circuits on the two couplers off the path.
    Right: the number of null directions out of $3{,}763$, which depends on the cut-off except in the first, second, and last rows, where a gap separates the null eigenvalues.
  }
  \label{fig:identifiability}
\end{figure}

Figure~\ref{fig:identifiability} shows, for six sets of circuits, how much of each quantity the Fisher information leaves undetermined.
With the 86 circuits of the families A--E, R, V that we analyzed first (third row), 896 directions are null at our cut-off.
Besides the gauge and the SPAM redundancy, they affect two groups of quantities.
The first is the $CZ$ noise.
On the two couplers off the path, which only four V circuits of this set use, its angles lie almost entirely in the null space, and on the other couplers partly.
The second is the split between the dephasing of single-qubit moments and the depolarizing error of the single-qubit gates, which we call the gate--idle split (null fractions up to $0.58$ in these two columns).
In these families a qubit idles in a single-qubit moment between two of its own gates only in the V circuits, so the data mostly constrain the composite of the gate and idle channels, not each alone.

The family H largely separates idling from gate errors (fourth row), and the family X, shallow circuits that entangle the qubits over every coupler, determines the $CZ$ noise (fifth row).
With both, as in the full training set (last row), the null space shrinks to 165 directions, separated from the rest of the spectrum by a gap.
They are the gauge (10), the SPAM redundancy (154), and one direction that trades the gate noise channel of the qubit at one end of the path against its idle channel in single-qubit moments.
Every gauge-invariant quantity is then determined except the gate--idle split of that qubit, whose null fraction is $0.13$.
With all 160 training circuits, the median error bars are $3.5 \times 10^{-3}$ and $8.4 \times 10^{-3}$~rad for the swap angle and the conditional phase, $3.3 \times 10^{-3}$ for the incoherent part of the $CZ$ noise, and $1.3 \times 10^{-3}$ for idle relaxation.
Restricted to rank-preserving changes (see sec.~\ref{sec:fisher_method}), these four bars shrink by factors of $1.5$ to $3.5$.
With this restriction the preparation stays ideal and fixes the gauge, so that the readout errors $p_{01}$ and $p_{10}$ are determined.
The unrestricted bar of the gate depolarizing error, $3.9 \times 10^{-3}$, exceeds its true value.
At the fitted multi-circuit model the same analysis gives bars of the $CZ$ noise at most $6\%$ larger.

\begin{table}[htbp]
  \centering
  \caption{
    Mean absolute errors of the learned channels with respect to the QVM's over $n$ channel instances.$^{\mathrm{a}}$
  }
  \label{tab:truth}
  \begin{tabular}{lccccc}
    \toprule
    & & True & \multicolumn{3}{c}{Mean absolute error} \\
    \cmidrule(lr){4-6}
    Quantity & $n$ & value & Multi & Single & Patch \\
    \midrule
    Idle relaxation $\gamma$ & 20 & 5.0e-4 & 1.5e-4 & 4.3--6.6e-4 & 2.0e-4 \\
    Idle dephasing & 20 & 6.8e-4 & 2.9e-4 & 4.3--9.7e-4 & 5.2e-4 \\
    Gate depolarizing & 10 & 1.9e-4 & 2.5e-4 & 1.4--5.6e-4 & 2.4e-4 \\
    $CZ$ phase $\phi$ & 11 & 5.5e-2 & 4.9e-3 & 4.2--6.3e-2 & 3.2e-2 \\
    $CZ$ swap angle $\vartheta$ & 11 & 2.2e-2 & 1.6e-3 & 1.4--2.1e-2 & 9.5e-3 \\
    $CZ$ incoherent & 11 & 3.1e-3 & 1.5e-3 & 2.2--12e-3 & 2.3e-3 \\
    Readout $p_{01}$ & 10 & 9.5e-3 & 1.0e-3 & 7.6--34e-3 & 1.9e-3 \\
    Readout $p_{10}$ & 10 & 4.1e-3 & 1.0e-3 & 1.8--43e-3 & 2.1e-3 \\
    Readout correlation & 11 & 0 & 1.2e-4 & 3.6--33e-3 & 3.0e-4 \\
    Preparation error & 10 & 0 & 7e-4 & 1.2--9.0e-3 & 1.6e-3 \\
    \bottomrule
  \end{tabular}
  \par\vspace{3pt}
  \begin{minipage}{\columnwidth}
    \footnotesize
    $^{\mathrm{a}}$The learned channels are taken after the second stage.
    $n$: number of channel instances in the mean, one per qubit (10), per coupler (11), or per qubit and moment class (20, idle rows).
    True value: mean absolute value of the true quantity.
    Single: smallest and largest error among the 12 single-circuit models.
    Idle relaxation $\gamma$ and dephasing: amplitude-damping and phase-flip probabilities.
    Gate depolarizing: probability of a Pauli error.
    $CZ$ rows: quantities of sec.~\ref{sec:fisher_method}, angles in rad.
    Readout correlation: largest deviation of a coupler's joint readout from independence.
    Preparation error: probability of $\ket{1}$ after the preparation.
    The preparation and readout errors include the correlated channels.
  \end{minipage}
\end{table}

The multi-circuit model is closer to the truth than all single-circuit models in every quantity but the gate depolarizing error (see table~\ref{tab:truth}).
The errors of the $CZ$ angles are on average below a tenth of the angles, and those of relaxation and dephasing below half of their values.
In units of the unrestricted Cram\'er--Rao bars of the 160 circuits, the median deviation of the multi-circuit model from the truth is at most $0.42$ in every determined quantity, that is, within the statistical error.
However, for the idle errors, the gate depolarizing error, and the incoherent part of the $CZ$ noise the bars are comparable to or larger than the true values.
In the same units, the median deviation of the patch control is $3.1$ in the conditional phase and $1.7$ in the swap angle, beyond the statistical error.

Two biases remain.
First, the multi-circuit model and the patch control put part of the readout error into the preparation, where the truth has none.
Such shifts are of the kind the gauge allows, which no data can resolve.
Second, the incoherent part of the $CZ$ noise is biased upward.
Four of the 11 true $CZ$ noise channels have no incoherent part, and an estimator confined to CP maps cannot fluctuate below zero there~\cite{Schwemmer:2014cig}.
On the other seven, the bias falls with the number of shots: in fits to counts resampled from the true distributions, the median overestimate is about $20\%$ at the original number of shots and $8\%$ with four times as many.

The model can also carry crosstalk channels, which the QVM does not have.
Trained with crosstalk channels after the $CZ$ gates~\footnote{
  On the Sycamore processor, simultaneous operation raised the two-qubit gate error from $0.36\%$ to $0.62\%$ but the single-qubit gate error only from $0.15\%$ to $0.16\%$~\cite{Arute:2019zxq}, which points to the two-qubit gates as the main source of crosstalk.
}, it is not distinguished by held-out NLL from the model without, and these channels stay at a process infidelity of $2 \times 10^{-3}$ from the identity on average: channels absent from the truth do not vanish by themselves.

\subsection{Patch-learning control}
\label{sec:patch}

\begin{table}[htbp]
  \centering
  \caption{
    Multi-circuit model against the patch control on the $n$ test circuits of each family:
    mean TV to the true distribution and verdicts of the multi-circuit model.
  }
  \label{tab:patch}
  \begin{tabular}{lcccc}
    \toprule
    Test family & $n$ & TV (multi) & TV (patch) & Win/tie/loss \\
    \midrule
    A & 6 & 0.0063 & 0.0068 & 2/4/0 \\
    B & 5 & 0.0062 & 0.0134 & 3/2/0 \\
    C & 2 & 0.0115 & 0.0408 & 2/0/0 \\
    D & 2 & 0.0066 & 0.0305 & 2/0/0 \\
    E & 2 & 0.0102 & 0.0451 & 2/0/0 \\
    R & 7 & 0.0129 & 0.0245 & 6/1/0 \\
    V & 1 & 0.0068 & 0.0231 & 1/0/0 \\
    Algorithms & 11 & 0.0134 & 0.0142 & 8/3/0 \\
    \midrule
    All & 36 & 0.0103 & 0.0192 & 26/10/0 \\
    \bottomrule
  \end{tabular}
\end{table}

By held-out NLL (see table~\ref{tab:patch}), the multi-circuit model wins 26 and loses none of the 36 comparisons with the patch control, although its TV to the truth is larger in five of the 36.
On the families C--E and V every comparison is a win and the TV to the truth is three to five times smaller.
The patch control is close to the multi-circuit model on the single-qubit channels but misidentifies the coherent errors of the $CZ$ gates (see table~\ref{tab:truth}).

The Fisher information in fig.~\ref{fig:identifiability} explains why.
The circuits of the control leave a null space of $2{,}715$ directions, and the $CZ$ angles lie almost entirely in it on every coupler.
As said in sec.~\ref{sec:dominance}, the rank of the Fisher information of one circuit is at most the number of its independent outcome probabilities.
Under a change of any channel but a correlated SPAM channel, the output stays a product over the patches, and each two-qubit patch contributes at most $2^2 - 1 = 3$ to the rank.
Each P circuit indeed adds three directions of a $CZ$ noise channel, so the 240 coordinates of that channel need at least 80 such circuits per coupler, whereas the control has about five circuits per coupler (B and P), far fewer than GST would use.
A circuit observed jointly on $n$ qubits can add up to $2^n - 1$ directions.
The lower bound on the number of circuits thus falls exponentially with the jointly observed width, but wide circuits need a simulator tractable at that width, here the MPDO.

\subsection{Results at 16 qubits}
\label{sec:wide}

We repeat the study on 16 qubits, extending the path of the 10 qubits by six (17 couplers).
A density matrix of 16 qubits takes 34~GB in single precision, making exact training and the exact faithfulness screen impractical.
The screen instead estimates the TV between $\chi = 8$ and $\chi = 16$ from the model probabilities of 1{,}024 training shots of each circuit, with the same thresholds, under a model learned at 10 qubits and extended to the new qubits.
It keeps 191 of 202 circuits of the families A--E, H, R, V, and X (139 for training, 22 for validation, and 30 of the families A--E, R, V for testing),
each with $16{,}384$ training and $16{,}384$ evaluation shots.
Since most of the $2^{16}$ outcomes are never observed, model probabilities are computed only for the observed outcomes, which suffices for the loss and the NLL.
The true output distributions are not computed, so we report no TV to the truth.
One loss-and-gradient evaluation of a circuit takes up to about 30~s on one core.

\begin{table}[htbp]
  \centering
  \caption{
    Mean absolute errors of the learned channels with respect to the QVM's (16 qubits), as in table~\ref{tab:truth} but with 10 single-circuit models.
    Last row: win/tie/loss of the multi-circuit model on the 30 test circuits, summed over the 10 single-circuit models and against the patch control.
  }
  \label{tab:wide}
  \begin{tabular}{lccc}
    \toprule
    & \multicolumn{3}{c}{Mean absolute error} \\
    \cmidrule(lr){2-4}
    Quantity & Multi & Single & Patch \\
    \midrule
    Idle relaxation $\gamma$ & 3.8e-4 & 4.7--5.6e-4 & 2.3e-4 \\
    Idle dephasing & 4.0e-4 & 3.7--7.1e-4 & 3.4e-4 \\
    Gate depolarizing & 2.5e-4 & 2.6--5.1e-4 & 2.2e-4 \\
    $CZ$ phase $\phi$ & 6.8e-3 & 4.0--6.3e-2 & 2.2e-2 \\
    $CZ$ swap angle $\vartheta$ & 3.4e-3 & 1.5--2.3e-2 & 1.0e-2 \\
    $CZ$ incoherent & 2.6e-3 & 1.8--8.9e-3 & 2.9e-3 \\
    Readout $p_{01}$ & 5.5e-3 & 12--81e-3 & 6.5e-3 \\
    Readout $p_{10}$ & 2.6e-3 & 2.0--96e-3 & 3.9e-3 \\
    Readout correlation & 9e-5 & 8.5--39e-3 & 1.3e-4 \\
    Preparation error & 6e-5 & 1.2--24e-3 & 1e-5 \\
    \midrule
    Win/tie/loss & -- & 300/0/0 & 18/6/6 \\
    \bottomrule
  \end{tabular}
\end{table}

The multi-circuit model wins all 300 comparisons with the 10 single-circuit models, trained on circuits of the families A--E, R, and V (see table~\ref{tab:wide}), all with $z \le -4.6$, and also after the first stage alone.
It recovers the $CZ$ angles 4--9 times more accurately than they do.
The patch control is trained on 116 circuits of the families A, B, H, and P, with P on all 17 couplers.
The full training set omits the P circuits here, as at 10 qubits they determine no direction that the other families leave undetermined.
The multi-circuit model wins on 18 test circuits and loses on six, all from the families A and B on which the control is trained.
The control's errors in the $CZ$ angles are about three times larger than those of the multi-circuit model (six times at 10 qubits), while its errors in the idle noise, the single-qubit gate noise, and the preparation are smaller.
Compared with the truth, the multi-circuit model underestimates two quantities here, which it does not at 10 qubits.
On 12 of the 16 qubits the learned idle relaxation of single-qubit moments is below $5 \times 10^{-5}$, against true values of $3$--$7 \times 10^{-4}$.
The readout errors, whose true values are $1.5$--$19 \times 10^{-3}$, are learned too small on every qubit, $p_{01}$ at half and $p_{10}$ at a quarter of their true values in the median.
We have not established why the model underestimates these two quantities.

Identifiability at 16 qubits cannot be checked with the exact Fisher information, and one computed through the MPDO would undercount the null space, since truncation breaks the redundancies of the model.
Then we rely on the circuit families, whose design the 10-qubit analysis motivates.

\section{Conclusion}
\label{sec:conclusion}

We trained a generic, device-wide Kraus noise model on many circuits at once through a differentiable MPDO and tested it on a simulator whose noise is known.
Where the truncated simulator is faithful, the multi-circuit model beats every single-circuit model in every comparison, at 10 and at 16 qubits, although at 16 qubits it underestimates readout errors and idle relaxation in single-qubit moments.
The Fisher information shows which circuit families identifiability requires.
Once single-qubit layers with idle gaps and shallow circuits that entangle all qubits are added, the 10-qubit training set determines every direction but one, apart from the gauge and the SPAM redundancy, which do not affect predictions.
A control trained only on circuits whose outputs factorize into patches leaves the coherent errors of the $CZ$ gates almost undetermined.

The approach relies on a tensor network for the following reasons.
Pauli models cannot represent the coherent errors~\cite{Wallman:2015uzh,Carignan-Dugas:2023bin} and amplitude damping of untwirled circuits.
Exact density matrices cost $4^n$, state-vector trajectories~\cite{Isakov:2021xrw} give only stochastic estimates of the likelihood and its gradient, and two-qubit patches need at least 80 circuits per coupler (see sec.~\ref{sec:patch}).
An MPDO gives a deterministic, differentiable likelihood for the wide circuits that carry the information, at a cost linear in the width for a fixed bond dimension.
For random circuits, noise limits the operator entanglement~\cite{Noh:2020xbq} and contracts truncation errors~\cite{Wei:2026rae}, although an MPDO fails beyond a depth of the order of the inverse error rate~\cite{Guo:2023dqn}.

The test on the QVM leaves open how the approach fares on hardware.
The QVM is Markovian and local, without the memory effects and crosstalk of real hardware.
Our model assumes that one channel serves every single-qubit gate of a qubit and every $CZ$ of a coupler, that a channel does not depend on the operations around it, that idling takes one of a few moment durations, and that the qubits do not leak.
The QVM obeys all four, hardware may violate each of them, and the Fisher analysis does not test them.
The training itself uses only counts as data and can be applied to hardware, where the screen and the Fisher analysis would be run at the fitted model.

\printbibliography

\end{document}